\pdfoutput=1
\documentclass[11pt,letterpaper]{article}

\usepackage[T1]{fontenc}
\usepackage[utf8]{inputenc}
\usepackage{lmodern}
\usepackage{microtype}
\usepackage{amsmath,amssymb}
\usepackage[letterpaper,margin=1in]{geometry}
\usepackage{graphicx}
\usepackage{booktabs}
\usepackage{tabularx}
\usepackage{array}
\usepackage{enumitem}
\usepackage[font=small,labelfont=bf]{caption}
\usepackage[numbers,sort&compress]{natbib}
\usepackage{xcolor}
\usepackage[colorlinks=true,allcolors=blue!55!black]{hyperref}
\usepackage[nameinlink,noabbrev,capitalise]{cleveref}

\newcolumntype{R}[1]{>{\raggedleft\arraybackslash}p{#1}}
\crefname{appendix}{Appendix}{Appendices}

\hypersetup{
  pdftitle={What does it cost an AI reviewer to find a bug?},
  pdfauthor={Tuhin Kanti Sharma}
}

\setlist{itemsep=2pt, topsep=3pt, parsep=1pt}
\newcommand{\tablenote}[1]{\par\vspace{3pt}\begin{minipage}{\linewidth}\footnotesize #1\end{minipage}}

\renewenvironment{abstract}{\begin{center}\bfseries\abstractname\end{center}\vspace{-4pt}}{\par\vspace{4pt}}

\title{What does it cost an AI reviewer to find a bug?}
\author{Tuhin Kanti Sharma\\[2pt] \normalsize Salesforce\\ \normalsize \href{mailto:tsharma@salesforce.com}{\texttt{tsharma@salesforce.com}}}
\date{December 2026}

\begin{document}
\maketitle

\begin{abstract}
\noindent Does more reasoning effort help an AI code reviewer find more bugs when it can post only a few comments? We tested seven AI models on 150 benchmark pull requests and on 160 historical and 20 new open-source pull requests. Without a comment limit, three of four models found a larger share of known bugs at high effort. These three models also posted more comments, and the gains disappeared when we matched comment counts. Under a two-comment limit, high effort increased the cost per matched bug for all five models. Only GPT-6.2 Sol found a significantly larger share of known bugs at high effort. At low effort, Claude Haiku 5.5 matched more known bugs than GPT-6.2 Sol and almost as many as Claude Sonnet 5.5, at one-twelfth of the cost per match. We replayed the historical pull requests with GPT-6 Luna and Claude Haiku 5.5. For both models, one low-effort pass cost less per bug that two AI judges confirmed than a high-effort pass or two low-effort passes. To control review cost and comment volume, we recommend that teams set a comment limit before each review and compare models at low effort. We also recommend that teams measure the cost per human-confirmed serious bug across all incoming pull requests, including reviews with no comments.
\end{abstract}

\section{Introduction}\label{sec:1}

Suppose that an AI reviewer reports a bug in its fifth comment. A benchmark counts this comment as a detection. A developer who reads only the first two comments does not see the bug.

An AI reviewer can catch more bugs if it posts more comments. However, each added comment takes developer time to read. For this reason, a fair test of reasoning effort compares reviews that have the same number of comments. We used two methods to equalize comment counts. First, we cut each high-effort review to the number of comments in the matching low-effort review. This method does not let the model choose which findings to keep. Second, before each review, we told the model to report at most two findings per pull request (PR). We call this limit a comment cap.

Teams also pay for each review that finds no bugs. Routine changes, dependency updates, and failed reviews all use tokens. A study that measures cost only on PRs with known bugs underestimates the production cost of a reviewer.

We evaluated seven models on 150 benchmark PRs and 180 open-source PRs. The benchmark PRs come from AACR-Bench~\cite{zhang2026aacr} and a set of 16 PRs with no known bugs. The open-source PRs come from OpenFeature and Metabase: 160 historical replays and 20 new OpenFeature PRs. We asked two research questions:
\begin{itemize}
  \item \textbf{RQ1:} Does high reasoning effort help a model catch more bugs under a comment cap?
  \item \textbf{RQ2:} What does each caught bug cost when we count every incoming PR?
\end{itemize}

\Cref{sec:3} compares low and high effort at equal comment counts. \Cref{sec:4} compares them under a two-comment cap. \Cref{sec:5} compares the cost and detection results of five models at low effort. \Cref{sec:6} replays 160 historical PRs with GPT-6 Luna and Claude Haiku 5.5. It also runs Claude Sonnet 5.5 on the 20 new OpenFeature PRs. \Cref{sec:7} tests output limits, added context, and filtering. \Cref{sec:8} gives our recommendations and the limitations of the study.

\subsection*{Related work}

\paragraph{Test-time compute.} Snell et al.~\cite{snell2024scaling} showed that a smaller model can beat a larger model on some problems if it uses more inference compute. Ehrlich et al.~\cite{ehrlich2025codemonkeys} showed similar gains on software engineering tasks when tests can check each candidate solution. Chen et al.~\cite{chen2024overthinking} found that reasoning models often use much more compute than easy problems need. We test whether more reasoning effort helps when a reviewer can post only two comments.

\paragraph{Automated code review.} Earlier studies trained models to generate review comments and to revise code, with datasets of past reviews~\cite{li2022codereviewer,tufano2022pretrained}. AACR-Bench~\cite{zhang2026aacr} gives full repository context and scores reviews against defects that experts verified. In an industrial study, Cihan et al.~\cite{cihan2025practice} found that developers resolved 73.8\% of the comments from an LLM review tool. The average PR closure time also increased. These studies did not test reasoning effort, comment limits, or the cost per bug across all incoming PRs.

\paragraph{LLM judges.} Zheng et al.~\cite{zheng2023judging} found that strong LLM judges agreed with human preferences more than 80\% of the time. The judges also showed position, verbosity, and self-enhancement biases. Our study uses LLM judges to match and confirm bugs. For this reason, we report cross-model audits and a blinded author audit (\cref{note:T14}).

\section{Study design}\label{sec:2}

We gave each model the same code changes and surrounding context at both effort levels. A SHA-256 hash check confirmed that the inputs were identical. We disabled repository browsing and tool use (\cref{note:T1}). Only the context-size test in \cref{sec:7} changed the surrounding code.

We evaluated seven review models in two price tiers:
\begin{itemize}
  \item \textbf{Higher-cost:} GPT-6.2 Sol and Claude Sonnet 5.5.
  \item \textbf{Low-cost:} GPT-6 Luna, Claude Haiku 5.5, Gemini 4 Hydrogen, Gemini 4 Neon, and DeepSeek V4.1 Flash.
\end{itemize}

After this section, we use short names: Sol, Sonnet, Luna, Haiku, Hydrogen, Neon, and DeepSeek. Each model ran at low and high reasoning effort. DeepSeek has no low or high setting, so we used \texttt{none} and \texttt{medium}. \Crefrange{note:T1}{note:T15} give the harness details, pre-specified plans, statistical tests, cost calculations, and model IDs. The code, prompts, and analysis outputs are at \url{https://github.com/tuhinkanti/papers/tree/main/cost-of-a-bug}.

We use these definitions:
\begin{itemize}
  \item \textbf{\boldmath Comment cap ($K$):} An instruction, given before the review, that limits a reviewer to at most $K$ comments per PR. We used $K = 2$ and $K = 5$. We also call this a comment limit.
  \item \textbf{Pass:} One review run of a model on a PR. For two passes, we combine the comments of both runs.
  \item \textbf{Matched bug:} A known bug that the judge links to a review comment.
  \item \textbf{Mean PR recall:} For each PR, we divided the number of matched bugs by the number of known bugs. Then we averaged these fractions across PRs. Each PR has equal weight, so 1 match of 2 bugs counts as 50\%, and 1 match of 10 bugs counts as 10\%. The 20-PR pilot in \cref{sec:7} reports pooled recall across all bugs.
  \item \textbf{Judges:} A blind LLM judge compared each comment with the expert-verified bug list. GLM-5.3 judged all capped benchmarks, and cross-family judges judged the uncapped experiments (\cref{note:T2,note:T4}). GPT-6.2 Astra, GPT-6.3 Astra, and Claude Opus 5.5 audited the judge results. The author also did a blinded audit of 138 items (\cref{note:T10,note:T12,note:T14}).
  \item \textbf{Confirmed bug:} The open-source PRs have no list of known bugs. On these PRs, a bug is confirmed only when two AI judges both confirm it.
  \item \textbf{Serious bug:} A bug with P0 or P1 severity.
  \item \textbf{Clean PR:} A PR with no known bugs. We selected candidate PRs that matched the size of the 20 pilot PRs with bugs, within 35\% of the changed lines. The author reviewed each candidate before the study and confirmed that it had no material bugs. The author did not review the 2 Rust candidates, so we excluded them. This check kept 16 PRs in five languages (\cref{note:T1}).
  \item \textbf{Silent review:} A review with zero comments. A clean PR does not always get a silent review (\cref{sec:7}).
  \item \textbf{Cost per bug:} The total review cost divided by the number of matched bugs (benchmark PRs) or confirmed bugs (open-source PRs). We calculated cost from recorded token counts at December 2026 uncached API list rates. This method removes the effect of prompt caching. API prices change over time, so cost ratios (such as $12\times$) are the main comparison. A run that timed out or returned malformed output counts as zero matches at full cost (\cref{note:T8,note:T9}).
\end{itemize}

We report 95\% confidence intervals (CIs) from a percentile bootstrap with 10,000 resamples. For the benchmark PRs, we resampled repositories, because PRs from the same repository can be correlated. For the 20-PR pilot and the open-source PRs, we resampled PRs. The clean-PR analysis used 5,000 PR resamples. For the pre-specified contrasts, we computed p-values with a sign-flip permutation test on repository totals. Then we applied the Holm correction. Before the 75-PR test, we defined a meaningful gain as an increase of at least 5 percentage points (pp) in mean PR recall. A CI wholly below $+5$~pp rules out a meaningful gain. A CI that includes both 0 and $+5$~pp is inconclusive. The code in the repository gives the random seeds.

We ran five experiments (\cref{tab:design}). The benchmark set has 150 PRs: 134 PRs with known bugs in four separate sets, and 16 clean PRs. The open-source set has 180 PRs from two projects: 80 historical and 20 new OpenFeature PRs, and 80 historical Metabase PRs.

\begin{table}[!htb]
\caption{Overview of the five experiments. $K$ is the maximum number of comments per PR.}\label{tab:design}
\footnotesize
\begin{tabularx}{\linewidth}{@{}>{\raggedright\arraybackslash}p{0.85in}>{\raggedright\arraybackslash}p{1.55in}>{\raggedright\arraybackslash}p{0.80in}X>{\raggedright\arraybackslash}p{1.05in}c@{}}
\toprule
Experiment & PRs and runs & Comment cap & Question & Models & Section \\
\midrule
Review-length check & 16 PRs with bugs from 15 repositories (759 of 768 reviews scored, in three context settings) & None, then cut to match & Does high effort find more bugs at equal comment counts? & Sol, Luna, Neon, Hydrogen & 3 \\
Capped benchmarks and repeat runs & 23 initial PRs ($K = 2$ and $K = 5$). 75 pre-specified PRs (1,125 runs). 392 repeat runs on the same 98 PRs (Study B). 16 clean PRs. & $K = 2$ ($K = 5$ on the 23 initial PRs) & Does high effort find more bugs under a cap? How do five models compare? How much do repeat runs vary? & Sol, Sonnet, Luna, Haiku, Hydrogen & 4, 5 \\
Open-source PR streams & 80 historical and 20 new OpenFeature PRs. 80 historical Metabase PRs (68 complete). Audit of 56 silent user PRs. & $K = 2$ & How do silent and bot PRs change the cost per bug? What do silent reviews miss? & Luna and Haiku (160 historical PRs), Luna and Sonnet (20 new PRs), Astra and Opus (audit) & 6 \\
Clean PRs and early pilot & 16 clean PRs (576 runs). 20 pilot PRs with bugs (241 known bugs). & None & Which operational risks appear without a cap, such as comments on clean PRs and token cutoffs? & Sonnet, Sol, DeepSeek & 7 \\
Added context and filtering & Context-size tests (pilot and 16-PR set). A 10-PR test of a second filter pass. & None & Can added repository code or a second filter pass replace high effort? & Sol, Luna, Sonnet, DeepSeek, Neon, Hydrogen & 7 \\
\bottomrule
\end{tabularx}
\end{table}

\section{Recall at equal comment counts}\label{sec:3}

\paragraph{Setup.} We used 16 PRs with bugs from 15 repositories. Each model reviewed each PR two times at each effort level. Each model saw the PR diff and the relevant repository files, with no comment cap. The same test also ran two other context settings for \cref{sec:7}. Claude Sonnet 5.5 at low effort judged the reviews and scored 759 of the 768 reviews in the three settings. We did not test Claude reviewers here, so the judge came from a different model family than each reviewer (\cref{note:T4}).

Without a comment cap, Neon, Hydrogen, and Sol had higher mean PR recall at high effort, and all three CIs were above zero. These three models also posted more comments at high effort. Luna was different. Its gain had a CI that included zero, and it posted fewer comments at high effort (\cref{tab:volume}).

To separate the effect of effort from the effect of review length, we matched comment counts after each review was complete. On each PR, we kept the low-effort review as written. From the high-effort review, we kept at most the same number of comments, with the most severe comments first. For example, if the low-effort review had three comments and the high-effort review had six, we kept the three most severe high-effort comments. If the high-effort review was shorter, we kept all of its comments.

\begin{figure}[!htb]
\centering
\includegraphics[width=\linewidth]{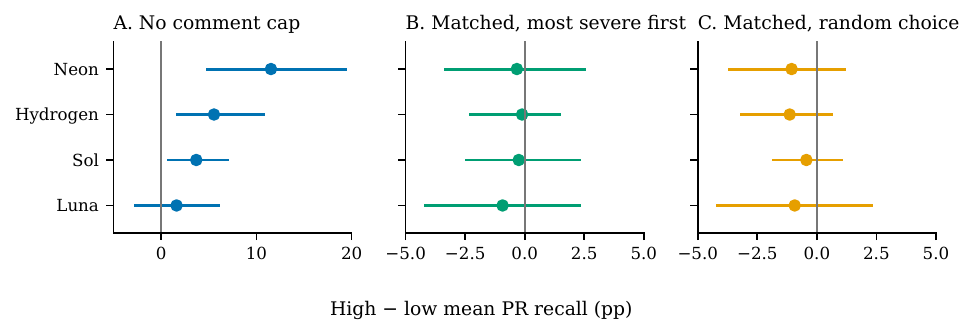}
\caption[Change in mean PR recall from low to high effort on 16 PRs with bugs]{Change in mean PR recall from low to high effort on 16 PRs with bugs. Bars show 95\% CIs from a repository bootstrap.\newline
Panel A: No comment cap.\newline
Panel B: High-effort reviews cut to the low-effort comment count, with the most severe comments first.\newline
Panel C: Expected difference for a random choice of the same number of high-effort comments.\newline
Panels B and C use a narrower horizontal scale than Panel A.}\label{fig:volume}
\end{figure}

After this match, all four 95\% CIs included zero. We also calculated the expected difference if we chose the same number of high-effort comments at random. This difference was also small, and all four CIs included zero (\cref{fig:volume}). Thus, the result did not depend on how we ranked severity.

This method does not let a model choose which comments to keep. \Cref{sec:4} tests a cap that the model gets before the review.

\begin{table}[!htb]
\caption{Change in mean PR recall from low to high effort on 16 PRs with bugs, before and after we matched comment counts. Values are in pp, with 95\% CIs from a repository bootstrap.}\label{tab:volume}
\footnotesize
\setlength{\tabcolsep}{4pt}
\begin{tabularx}{\linewidth}{@{}l>{\raggedright\arraybackslash}p{1.25in}XXX@{}}
\toprule
Model & Total comments (32 reviews), low to high & No cap & Matched, most severe first & Matched, random choice \\
\midrule
Neon & 55 to 104 & $+11.53$ [$+4.86$, $+19.37$] & $-0.33$ [$-3.33$, $+2.50$] & $-1.06$ [$-3.68$, $+1.17$] \\
Hydrogen & 26 to 62 & $+5.55$ [$+1.72$, $+10.77$] & $-0.11$ [$-2.26$, $+1.47$] & $-1.14$ [$-3.17$, $+0.63$] \\
Sol & 78 to 106 & $+3.69$ [$+0.80$, $+6.94$] & $-0.25$ [$-2.43$, $+2.30$] & $-0.44$ [$-1.82$, $+1.02$] \\
Luna & 37 to 34 & $+1.62$ [$-2.68$, $+6.02$] & $-0.93$ [$-4.17$, $+2.31$] & $-0.93$ [$-4.17$, $+2.31$] \\
\bottomrule
\end{tabularx}
\end{table}

\section{Reasoning effort under a two-comment cap}\label{sec:4}

This section reports three tests with a two-comment cap ($K = 2$). In the first test, five models reviewed 75 new benchmark PRs from 40 repositories, with 1,125 reviews in total. The second test is an earlier test on 23 PRs at $K = 2$ and $K = 5$. In the third test, Study B ran 392 new Luna reviews on all 98 PRs (\cref{note:T5,note:T9,note:T10,note:T11,note:T12,note:T13}).

\subsection{Pre-specified test on 75 new PRs}\label{sec:4.1}

We pre-specified a test on 75 new AACR-Bench PRs from 40 repositories, with 493 known bugs. The system prompt told each model to post at most two comments per PR. We applied the pre-specified $+5$~pp rule from \cref{sec:2}.

Each of the five models reviewed each PR in three passes: two low-effort passes (\texttt{low1} and \texttt{low2}) and one high-effort pass (\texttt{high}). The second low pass has two uses. It measures the change from one run to the next (\texttt{low2} $-$ \texttt{low1}). It also gives a two-pass baseline that combines \texttt{low1} and \texttt{low2}, with up to four comments per PR. GLM-5.3 graded all reviews blind. On the sampled reviews in each batch, the Astra auditors agreed with GLM-5.3 on 80\% to 90\% of the reviews (\cref{note:T10,note:T12,note:T13}).

\begin{figure}[!htb]
\centering
\includegraphics[width=\linewidth]{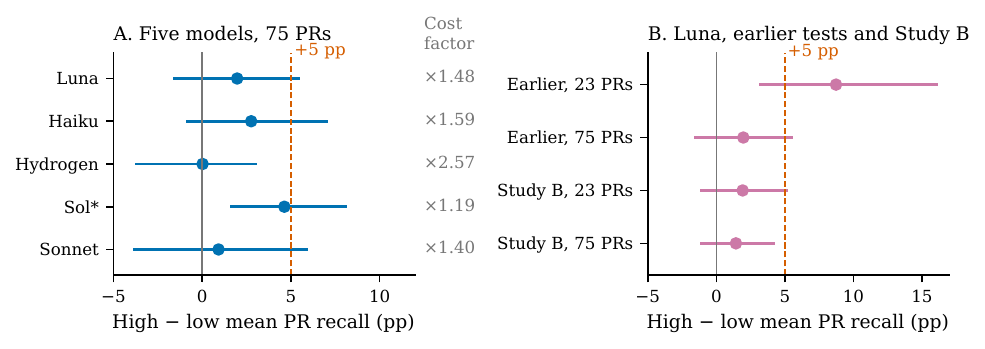}
\caption[Gains from high effort with a two-comment cap, and the Study B repeatability check]{Gains from high effort with a two-comment cap, and the Study B repeatability check.\newline
Panel A: High $-$ low1 mean PR recall for the five models on the same 75 PRs. Dots show the estimates, and bars show 95\% CIs. An asterisk marks a gain that is significant after Holm correction (\cref{note:T10,note:T12,note:T13}).\newline
Panel B: Luna gains on the 23 original PRs and the 75 new PRs, from the earlier tests and from Study B. Bars show 95\% CIs (\cref{note:T11}).}\label{fig:k2}
\end{figure}

At high effort, only Sol had a significant gain in mean PR recall: $+4.63$~pp (95\% CI $+1.63$ to $+8.08$). Without the two unresolved low-effort grades, the gain was $+3.38$~pp. The CI includes gains above $+5$~pp, so the data does not show if the gain is meaningful. For Hydrogen, the CI was wholly below $+5$~pp, so we ruled out a meaningful gain. The results for Luna, Haiku, and Sonnet were inconclusive. For all five models, high effort increased the cost per matched bug by a factor of 1.19 to 2.57 (\cref{tab:k2} and \cref{fig:k2}, Panel~A).

\begin{table}[!htb]
\caption{Results on the 75 pre-specified PRs with a two-comment cap ($K = 2$).}\label{tab:k2}
\scriptsize
\setlength{\tabcolsep}{3pt}
\begin{tabularx}{\linewidth}{@{}lR{0.5in}R{0.5in}XR{0.6in}R{0.9in}@{}}
\toprule
Model and pass & Matched bugs & Mean PR recall & High $-$ low1, pp (95\% CI), verdict & Comments per PR & Cost per matched bug (USD) \\
\midrule
GPT-6 Luna, low1 & 33 & 8.44\% & -- & 0.73 & 0.00254 \\
GPT-6 Luna, high & 33 & 10.40\% & $+1.97$ [$-1.55$, $+5.45$], inconclusive & 0.87 & 0.00376 ($1.48\times$) \\
GPT-6 Luna, two low & 44 & 10.57\% & -- & 1.51 & 0.00395 \\
Claude Haiku 5.5, low1 & 68 & 20.77\% & -- & 1.88 & 0.00344 \\
Claude Haiku 5.5, high & 68 & 23.54\% & $+2.76$ [$-0.81$, $+7.00$], inconclusive & 1.92 & 0.00548 ($1.59\times$) \\
Claude Haiku 5.5, two low & 96 & 26.45\% & -- & 3.69 & 0.00496 \\
Gemini 4 Hydrogen, low1 & 39 & 12.85\% & -- & 0.76 & 0.00650$^*$ \\
Gemini 4 Hydrogen, high & 45 & 12.87\% & $+0.02$ [$-3.69$, $+3.01$], ruled out & 1.16 & 0.01668$^*$ ($2.57\times$) \\
Gemini 4 Hydrogen, two low & 46 & 13.67\% & -- & 1.47 & 0.01102$^*$ \\
\midrule
GPT-6.2 Sol, low1 & 45 & 12.37\% & -- & 1.51 & 0.04004 \\
GPT-6.2 Sol, high & 51 & 17.00\% & $+4.63$ [$+1.63$, $+8.08$], significant, CI includes $+5$~pp & 1.61 & 0.04747 ($1.19\times$) \\
GPT-6.2 Sol, two low & 55 & 15.97\% & -- & 3.00 & 0.06550 \\
Claude Sonnet 5.5, low1 & 73 & 22.42\% & -- & 1.84 & 0.04168$^\dagger$ \\
Claude Sonnet 5.5, high & 75 & 23.33\% & $+0.92$ [$-3.80$, $+5.90$], inconclusive & 1.68 & 0.05847$^\dagger$ ($1.40\times$) \\
Claude Sonnet 5.5, two low & 98 & 28.82\% & -- & 3.73 & 0.06251$^\dagger$ \\
\bottomrule
\end{tabularx}
\tablenote{The two-low row combines \texttt{low1} and \texttt{low2} and allows up to four comments per PR. A malformed JSON reply or an unresolved judge grade counts as zero matched bugs at full cost. Luna \texttt{low1} had 4 malformed replies. Haiku \texttt{low1}, \texttt{high}, and \texttt{low2} had 2, 1, and 1 unresolved grades. Hydrogen \texttt{high} had 1 malformed reply and 1 unresolved grade. Sol \texttt{low1}, Sonnet \texttt{low1}, and Sonnet \texttt{high} had 2, 6, and 1 unresolved grades. $^*$Hydrogen costs use the fast-tier rate of \$0.10 per million input tokens and \$0.50 per million output tokens. Each call includes about 11,000 fixed system-prompt tokens. At the standard Gemini rate of \$1.50 and \$7.50, all Hydrogen costs are 15 times higher, and the high/low1 ratio stays at 2.57 (\cref{note:T12}). $^\dagger$Sonnet costs use uncached API list rates. The CLI cost per matched bug was \$0.0777 for \texttt{low1}, \$0.0936 for \texttt{high}, and \$0.1162 for two low (\cref{note:T13}).}
\end{table}

\begin{itemize}
  \item Mean PR recall gives equal weight to each PR (\cref{sec:2}). This explains two results. First, Luna and Haiku had the same matched-bug counts at \texttt{low1} and \texttt{high}, but a slightly higher mean PR recall at \texttt{high}. Second, Hydrogen had 6 more matched bugs at \texttt{high}, but its mean PR recall did not change. When we dropped the unresolved grades, no low-cost verdict changed (\cref{note:T10,note:T12}).
  \item For Sonnet, the $+0.92$~pp gain became $-1.54$~pp when we dropped the seven PRs with an unresolved grade. High effort increased the latency per PR from 5.6~s to 18.4~s for Sonnet and from 11.9~s to 29.5~s for Sol. At high effort, Sol had a lower mean PR recall than Haiku at low effort (17.00\% and 20.77\%) (\cref{note:T13}).
  \item Between the two low-effort passes (\texttt{low2} $-$ \texttt{low1}), mean PR recall changed by 1~pp or less for Luna ($-0.62$~pp), Haiku ($-0.67$~pp), and Sol ($+1.02$~pp). For Sonnet, the change was $+2.34$~pp, and $+0.07$~pp without the unresolved grades. For Hydrogen, the change was $-2.73$~pp (95\% CI $-5.11$ to $-0.62$). This is larger than the Hydrogen high-effort gain of $+0.02$~pp (\cref{note:T12,note:T13}).
  \item We also compared \texttt{high} with the mean of the two low passes. The gain was $+4.12$~pp for Sol and $-0.25$~pp for Sonnet (95\% CI $-3.81$ to $+3.29$). The Sonnet CI is wholly below $+5$~pp, so this comparison rules out a meaningful gain for Sonnet (\cref{note:T13}).
  \item For each model, the two-low baseline matched more bugs than one high-effort pass, with up to four comments per PR. Its cost per matched bug was lower than \texttt{high} for Haiku and Hydrogen, and higher for Luna, Sol, and Sonnet (\cref{note:T10,note:T12,note:T13}).
\end{itemize}

\subsection{Comparison with the earlier 23-PR test}\label{sec:4.2}

An earlier test used 23 PRs from 16 repositories, with 217 known bugs, at $K = 2$. Its results were different from the 75-PR results in two directions. Luna and Hydrogen had significant gains at high effort, but these gains did not occur on the 75 PRs. Sol changed by $-1.55$~pp on the 23 PRs and gained $+4.63$~pp on the 75 PRs (\cref{note:T5,note:T9}). With a five-comment cap ($K = 5$) on the same 23 PRs, the Luna gain decreased from $+8.73$~pp to $+3.58$~pp. The Hydrogen gain increased from $+4.92$~pp to $+10.35$~pp (\cref{tab:early}).

\begin{table}[!htb]
\caption{Gain in mean PR recall from high effort on the earlier 23 PRs, with two comment caps.}\label{tab:early}
\footnotesize
\begin{tabularx}{\linewidth}{@{}Xrll@{}}
\toprule
Model & Paired PRs ($K = 2$, $K = 5$) & $K = 2$: high $-$ low, pp (95\% CI) & $K = 5$: high $-$ low, pp (95\% CI) \\
\midrule
GPT-6.2 Sol & 21, 23 & $-1.55$ [$-4.89$, $+1.62$] & $-1.00$ [$-3.79$, $+2.11$] \\
Claude Sonnet 5.5 & 21, not run & $+1.16$ [$-3.03$, $+5.19$] & not run \\
GPT-6 Luna & 23, 22 & $+8.73$ [$+3.19$, $+16.06$] & $+3.58$ [$-1.22$, $+7.34$] \\
Gemini 4 Hydrogen & 23, 23 & $+4.92$ [$+1.65$, $+8.88$] & $+10.35$ [$+5.37$, $+16.16$] \\
\bottomrule
\end{tabularx}
\tablenote{A paired PR has valid grades for both passes. Nineteen PRs have valid grades for Sol, Sonnet, and Luna (\cref{note:T5}). The author did a blind audit of 30 sampled $K = 2$ matches from this set. The audit confirmed 30 of 30 judge matches, 28 of 30 valid bugs, and 21 of 30 P1 bugs (\cref{note:T14}).}
\end{table}

The Luna gain decreased from $+8.73$~pp on the 23 PRs to $+1.97$~pp on the 75 PRs. The high-effort mean PR recall was almost the same on the two sets (10.33\% and 10.40\%). The \texttt{low1} mean PR recall was different by 6.84~pp (1.60\% and 8.44\%). In the 23-PR test, a second low-effort pass already had a mean PR recall of 5.90\% (\cref{note:T10}).

To find out if the difference continues, we ran a repeatability study (Study B). Study B ran each effort setting twice on all 98 PRs, with the same SHA-256-verified input packets. This gave 392 new Luna reviews at $K = 2$ on the 23 original PRs and the 75 new PRs. The Astra auditors agreed with GLM-5.3 on 54 of 60 sampled reviews (90\%) (\cref{tab:studyb}, \cref{fig:k2} Panel~B, and \cref{note:T11}).

\begin{table}[!htb]
\caption{Repeatability of GPT-6 Luna mean PR recall at $K = 2$ (Study B).}\label{tab:studyb}
\footnotesize
\begin{tabularx}{\linewidth}{@{}Xrrr@{}}
\toprule
Measure & Original 23 PRs & New 75 PRs & Difference (original $-$ new) \\
\midrule
Earlier tests, \texttt{low1} $\to$ \texttt{high} & 1.60\% $\to$ 10.33\% & 8.44\% $\to$ 10.40\% & -- \\
Earlier gain (\texttt{high} $-$ \texttt{low1}) & $+8.73$~pp & $+1.97$~pp & $+6.76$~pp \\
Study B, low $\to$ high (mean of 2 passes) & 7.93\% $\to$ 9.85\% & 8.08\% $\to$ 9.51\% & -- \\
Study B gain, pp (95\% CI) & $+1.92$ [$-1.11$, $+5.09$] & $+1.43$ [$-1.09$, $+4.15$] & $+0.49$ [$-3.54$, $+4.65$] \\
PRs with a recall change between repeat passes, low / high & 26.1\% / 13.0\% & 25.3\% / 14.7\% & -- \\
Mean absolute change between repeat passes, low / high (pp) & 3.27 / 2.24 & 4.60 / 3.68 & -- \\
\bottomrule
\end{tabularx}
\end{table}

In Study B, the difference between the two gains decreased from $+6.76$~pp to $+0.49$~pp (95\% CI $-3.54$ to $+4.65$). On the same 23 PRs, the low-effort mean PR recall increased to 7.93\%, close to the 8.08\% on the 75 new PRs. The high-effort mean PR recall stayed near 10\%. We ran Study B after the earlier tests. Thus, we cannot separate the change from one run to the next from changes in the model or the judge. The earlier second low pass at 5.90\% is consistent with run-to-run change.

Mean PR recall changed on fewer PRs between high-effort passes (13.0\% to 14.7\% of PRs) than between low-effort passes (25.3\% to 26.1\%). Across all PRs, the mean absolute change was about 1~pp smaller at high effort (2.24 and 3.68~pp) than at low effort (3.27 and 4.60~pp). Eleven low-effort retries have no usage record for the first attempt (\cref{note:T11}).

\section{Cost and mean PR recall at low effort}\label{sec:5}

This section compares the five models from \cref{sec:4} at low effort on the same 75 PRs. It also reports two checks. In the first check, two AI models and the author rated the severity of the known bugs. In the second check, four models reviewed the 16 clean PRs, and two AI auditors and the author checked the comments (\cref{note:T9,note:T12,note:T13,note:T14}).

\subsection{Five models on the same 75 PRs (\texorpdfstring{$K = 2$}{K = 2}, low effort)}\label{sec:5.1}

Mean PR recall gives the same weight to a minor style bug and a crash. For this reason, GPT-6.3 Astra and Claude Opus 5.5 rated all 493 known bugs on a scale of P0/P1 (serious), P2 (moderate), and P3 (minor) (\cref{note:T12}). Astra rated 74.4\% of the bugs as P3, and Opus rated 77.9\% as P3. Both models rated 12 bugs on 9 PRs as serious. At least one model rated 28 bugs on 18 PRs as serious.

The author rated 36 bugs and did not see the model labels (\cref{note:T14}). The set had the 28 bugs that at least one model rated as serious, plus 8 bugs that both models rated as P2. The author rated 23 of the 28 bugs as serious, including all 12 bugs that both models rated as serious. The author also rated 5 of the 8 P2 bugs as serious. Thus, the author set has 28 serious bugs on 18 PRs. The author agreed with the model labels on 20 to 26 of the 36 bugs ($\kappa = 0.19$ to $0.28$).

\begin{table}[!htb]
\caption{Five models at low effort on the same 75 PRs ($K = 2$).}\label{tab:models}
\scriptsize
\setlength{\tabcolsep}{3pt}
\begin{tabularx}{\linewidth}{@{}XR{0.85in}R{0.55in}R{0.95in}R{0.95in}R{0.8in}@{}}
\toprule
Model & Matched bugs (mean PR recall) & Comments per PR & Serious bugs, both models (mean PR recall) & Serious bugs, author (mean PR recall) & Cost per matched bug (USD) \\
\midrule
Claude Sonnet 5.5 & 73 (22.42\%) & 1.84 & 9 (77.8\%) & 14 (54.6\%) & 0.04168$^\dagger$ \\
Claude Haiku 5.5 & 68 (20.77\%) & 1.88 & 8 (72.2\%) & 13 (46.3\%) & 0.00344 \\
Gemini 4 Hydrogen & 39 (12.85\%) & 0.76 & 9 (83.3\%) & 14 (53.7\%) & 0.00650$^*$ \\
GPT-6.2 Sol & 45 (12.37\%) & 1.51 & 8 (77.8\%) & 11 (42.6\%) & 0.04004 \\
GPT-6 Luna & 33 (8.44\%) & 0.73 & 5 (44.4\%) & 7 (24.1\%) & 0.00254 \\
Claude Haiku 5.5, two low$^\ddagger$ & 96 (26.45\%) & 3.69 & 9 (83.3\%) & -- & 0.00496 \\
\bottomrule
\end{tabularx}
\tablenote{$^\ddagger$The two-low row allows up to four comments per PR. At \texttt{low1}, Sonnet had 6 unresolved grades, Haiku had 2, and Sol had 2. The Haiku two-low row also has 1 unresolved \texttt{low2} grade. For serious bugs, the mean PR recall uses only the PRs that have a serious bug: 9 PRs for the both-model set and 18 PRs for the author set. $^*$Hydrogen costs use the fast-tier rate from \cref{sec:4.1} (\cref{note:T12}). $^\dagger$Sonnet costs use uncached API list rates. The CLI cost was \$0.0777 per matched bug (\cref{note:T13}).}
\end{table}

\begin{figure}[!htb]
\centering
\includegraphics[width=\linewidth]{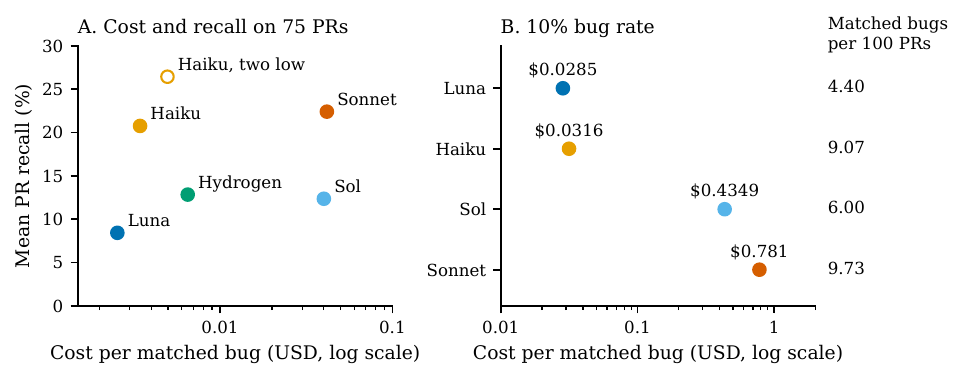}
\caption[Cost per matched bug and mean PR recall of five models at low effort]{Cost per matched bug and mean PR recall of five models at low effort ($K = 2$).\newline
Panel A: Uncached cost per matched bug (log scale) and mean PR recall on the 75 PRs (\cref{note:T13}).\newline
Panel B: Estimated cost per matched bug if 10\% of PRs have bugs and 90\% are clean (\cref{note:T9,note:T13}).}\label{fig:costrecall}
\end{figure}

At low effort on the 75 PRs (\cref{fig:costrecall}, Panel~A, and \crefrange{note:T12}{note:T14}):
\begin{itemize}
  \item Haiku matched 68 bugs, and Sol matched 45. The mean PR recall of Haiku was 8.40~pp higher (95\% CI $+3.64$ to $+13.90$), at one-twelfth of the cost per matched bug. At high effort, Sol still had a lower mean PR recall than Haiku at low effort, at 14 times the cost per matched bug. Haiku at high effort was 6.54~pp higher than Sol at high effort. At low effort, Sol and Hydrogen had almost the same mean PR recall ($-0.48$~pp, 95\% CI $-5.05$ to $+3.53$).
  \item Sonnet matched 73 bugs, and Haiku matched 68. The mean PR recall of Sonnet was 1.65~pp higher (95\% CI $-4.05$ to $+7.30$). Without the seven PRs with an unresolved grade, the difference was $+3.87$~pp. The Sonnet cost per matched bug was 12 times the Haiku cost at uncached list rates, and 22.6 times with the Sonnet CLI cost. At high effort, Sonnet and Haiku had almost the same mean PR recall ($-0.20$~pp), and Sonnet cost 10.7 times as much per matched bug.
  \item With up to four comments per PR, two low passes of Haiku matched 96 bugs for \$0.48 in total. One low pass of Sonnet matched 73 bugs for \$3.04. Two low passes of Sonnet matched 98 bugs for \$6.13.
  \item The mean PR recall of Sonnet was 10.05~pp higher than the mean PR recall of Sol (95\% CI $+5.38$ to $+15.27$). The Sonnet latency per PR was about half of the Sol latency (5.6~s and 11.9~s).
  \item For serious bugs at low effort, the mean PR recall of Sonnet, Hydrogen, Haiku, and Sol was 72.2\% to 83.3\% for the both-model set and 42.6\% to 54.6\% for the author set. These sets have only 9 and 18 PRs. At uncached list rates, Sol and Sonnet cost 8 to 12 times as much per serious bug as Haiku and Hydrogen. At high effort, the number of serious bugs changed by two or fewer for each model except Luna. For Luna, the author-rated serious bugs increased from 7 to 13, and the both-model serious bugs increased from 5 to 9 (\cref{note:T13,note:T14}).
\end{itemize}

\subsection{Comment volume on clean PRs and cost across all PRs}\label{sec:5.2}

To measure comment volume on PRs with no known bugs, four models (Luna, Sol, Haiku, and Sonnet) reviewed the 16 clean PRs at $K = 2$. Each model did one low-effort pass and one high-effort pass. Of the 128 reviews, 126 were valid (\cref{note:T9,note:T13}).

A team pays for every review, but many incoming PRs have no bugs. To show the effect of this, we assumed that 10\% of PRs have bugs. We did not measure this rate. For the PRs with bugs, we used the matched bugs and costs from the 75 PRs. For the clean PRs, we used the costs from the 16 clean PRs (\cref{tab:clean} and \cref{fig:costrecall}, Panel~B).

\begin{table}[!htb]
\caption{Comment volume on 16 clean PRs, and the estimated cost per matched bug if 10\% of PRs have bugs ($K = 2$).}\label{tab:clean}
\scriptsize
\setlength{\tabcolsep}{3pt}
\begin{tabularx}{\linewidth}{@{}XR{0.8in}>{\raggedright\arraybackslash}p{1.15in}>{\raggedright\arraybackslash}p{0.95in}R{0.65in}R{0.85in}@{}}
\toprule
Model & Mean PR recall, 75 PRs & Clean PRs, low effort: comments (per PR), silent reviews & Clean PRs, high effort: comments, silent reviews & Matched bugs per 100 PRs & Cost per matched bug at 10\% bugs (USD) \\
\midrule
GPT-6 Luna & 8.44\% & 14 (0.93), 5 of 15 & 12, 8 of 16 & 4.40 & 0.0285 \\
GPT-6.2 Sol & 12.37\% & 21 (1.40), 2 of 15 & 23, 3 of 16 & 6.00 & 0.4349 \\
Claude Haiku 5.5 & 20.77\% & 25 (1.56), 3 of 16 & 29, 1 of 16 & 9.07 & 0.0316 \\
Claude Sonnet 5.5 & 22.42\% & 31 (1.94), 0 of 16 & 24, 3 of 16 & 9.73 & 0.781 \\
\bottomrule
\end{tabularx}
\tablenote{One Luna low review and one Sol low review had no valid reply and no final usage record. Thus, these two rows have 15 valid PRs (\cref{note:T9,note:T13}).}
\end{table}

At high effort, the number of clean-PR comments decreased for Luna (14 to 12) and Sonnet (31 to 24). It increased slightly for Sol (1.40 to 1.44 per PR) and Haiku ($+0.25$ comments per PR, 95\% CI 0.00 to $+0.56$). At low effort, Haiku posted fewer clean-PR comments than Sonnet (25 and 31). Haiku also matched about twice as many bugs per 100 PRs as Luna (9.07 and 4.40), at almost the same cost per matched bug (\$0.0316 and \$0.0285). At the assumed 10\% bug rate, Sol and Sonnet cost 14 to 25 times as much per matched bug as Haiku.

We ran two blind audits on the 91 low-effort clean-PR comments to find the false alarms (\cref{note:T13,note:T14}). In the first audit, GPT-6.3 Astra and Claude Opus 5.5 classified all 91 comments and did not see the model names. Each auditor rated 15 of the 91 comments (16.5\%) as false positives. Both auditors rated the same 9 comments (9.9\%) as false positives ($\kappa = 0.52$ for false positive or not). The comments that both auditors rated as false positives were 0 of 21 for Sol, 2 of 25 (8.0\%) for Haiku, 3 of 31 (9.7\%) for Sonnet, and 4 of 14 (28.6\%) for Luna.

In the second audit, the author rated a blind sample of 32 comments, with 8 comments per model. The author rated 25 of the 32 comments (78.1\%) as valid defects: Luna 7, Haiku 7, Sonnet 6, and Sol 5. The author rated the other 7 comments (21.9\%) as nitpicks and rated none as false positives. On the same 32 comments, Astra rated 7 as false positives, Opus rated 6, and both rated 4. The author is not a maintainer of these repositories and read unfamiliar code in five languages from PR diffs and excerpts. Thus, the author possibly rated more comments as valid defects than maintainers would.

Neither audit showed a higher false-alarm share for Haiku than for Sonnet. The evidence has two limits. The human sample is small (8 comments per model). The two AI auditors gave the same four-class label to only 55\% of the comments.

\section{Open-source PR streams}\label{sec:6}

What does a bug cost when a team reviews every incoming PR, not only PRs with known bugs? On two open-source projects, one low-effort pass had the lowest cost per confirmed bug for Luna and for Haiku. The 75 benchmark PRs in \cref{sec:4,sec:5} all had known bugs. OpenFeature and Metabase have no complete list of bugs. Thus, we count a bug only when two blind AI judges confirm the same distinct failure on a PR. The review cost includes PRs that get zero comments.

We used four sets of PRs (\cref{note:T8,note:T9,note:T12,note:T14,note:T15}):
\begin{itemize}
  \item 80 historical PRs from the five OpenFeature SDK repositories, reviewed by Luna.
  \item 80 historical Metabase PRs, reviewed by Luna. The judges completed all three passes on 68 of these PRs.
  \item 20 new OpenFeature PRs, reviewed by Luna and Sonnet.
  \item A Haiku replay of all 160 historical PRs.
\end{itemize}

Each review used the $K = 2$ prompt and three passes (\texttt{low1}, \texttt{high}, and \texttt{low2}). Two AI auditors also reviewed all 56 silent user-opened PRs without a comment cap.

\Cref{tab:live} shows the original Luna replay. On the 80 OpenFeature PRs, one low-effort pass found 5 bugs, and one high-effort pass found 1 bug. High effort cost 11.5 times as much per bug. A second low-effort pass added 3 bugs, all from two related .NET PRs. On the 68 Metabase PRs, one low-effort pass found 3 bugs, and one high-effort pass found 4. The difference was $-0.015$ bugs per PR (95\% CI $-0.074$ to $+0.029$). Only the high-effort pass found the one bug that the judges rated P0/P1.

Bot accounts opened 54 of the 80 OpenFeature PRs (67.5\%). Luna posted zero comments on these PRs, but they used 39.8\% of the Luna review cost. On Metabase, bot accounts opened 5 of the 68 complete PRs.

\begin{table}[!htb]
\caption{GPT-6 Luna on the historical open-source PRs ($K = 2$), with the original judge procedure for each project. Costs use uncached API list rates.}\label{tab:live}
\footnotesize
\begin{tabularx}{\linewidth}{@{}Xrrrr@{}}
\toprule
Policy & Review cost (USD) & Confirmed bugs & P0/P1 & Cost per confirmed bug (USD) \\
\midrule
\multicolumn{5}{@{}l}{\emph{OpenFeature (80 PRs: 71 silent, 54 bot-opened)}} \\
One low & 0.01035 & 5 & 0 & \textbf{0.00207} \\
One high & 0.02383 & 1 & 0 & 0.02383 \\
Two low (deduplicated) & 0.02096 & 8 & 0 & 0.00262 \\
\midrule
\multicolumn{5}{@{}l}{\emph{Metabase (68 of 80 PRs complete: 40 silent, 5 bot-opened)}} \\
One low & 0.02299 & 3 & 0 & \textbf{0.00766} \\
One high & 0.05370 & 4 & 1 & 0.01343 \\
Two low (deduplicated) & 0.04562 & 3 & 0 & 0.01521 \\
\bottomrule
\end{tabularx}
\end{table}

The two Luna replays used different judge procedures. To compare Haiku with Luna, we pooled the comments of both models and removed the model and effort labels. The same two judges then graded all comments together. Thus, the Luna counts in \cref{tab:haiku} differ from the counts in \cref{tab:live}. For both models on both projects, one low-effort pass had the lowest cost per confirmed bug. For Haiku, one high-effort pass cost 1.8 times as much per bug on OpenFeature (95\% CI 0.57 to 3.77). On Metabase, it cost 2.5 times as much (95\% CI 1.76 to 3.94).

\begin{table}[!htb]
\caption{Haiku and Luna on the historical PRs ($K = 2$), graded together with one judge procedure. Costs use uncached API list rates. The Luna counts differ from \cref{tab:live} because of the joint grading. Bold marks the lowest cost per bug for each model on each project.}\label{tab:haiku}
\footnotesize
\begin{tabularx}{\linewidth}{@{}Xrrrr@{}}
\toprule
Model and policy & Review cost (USD) & Confirmed bugs & P0/P1 & Cost per confirmed bug (USD) \\
\midrule
\multicolumn{5}{@{}l}{\emph{OpenFeature (80 PRs)}} \\
Haiku, one low & 0.0458 & 4 & 0 & \textbf{0.0115} \\
Haiku, one high & 0.0821 & 4 & 0 & 0.0205 \\
Haiku, two low & 0.0870 & 6 & 0 & 0.0145 \\
Luna, one low & 0.0104 & 3 & 0 & \textbf{0.0035} \\
Luna, one high & 0.0238 & 2 & 0 & 0.0119 \\
Luna, two low & 0.0210 & 3 & 0 & 0.0070 \\
\midrule
\multicolumn{5}{@{}l}{\emph{Metabase (79 PRs, 1 unresolved)}} \\
Haiku, one low & 0.1032 & 10 & 0 & \textbf{0.0103} \\
Haiku, one high & 0.2363 & 9 & 1 & 0.0263 \\
Haiku, two low & 0.2064 & 10 & 0 & 0.0206 \\
Luna, one low & 0.0263 & 5 & 0 & \textbf{0.0053} \\
Luna, one high & 0.0633 & 5 & 0 & 0.0127 \\
Luna, two low & 0.0520 & 6 & 0 & 0.0087 \\
\bottomrule
\end{tabularx}
\end{table}

The OpenFeature result for Haiku is weak evidence. Each Haiku policy found only 4 to 6 bugs. The second low-effort pass alone cost \$0.0206 per bug, which is the same as high effort (\$0.0205). With the stricter grouping rule (\cref{note:T15}), high effort had the lowest cost per bug on OpenFeature. But each policy found only 1 or 2 bugs.

Haiku found more bugs than Luna, but it posted many more comments. On the 160 PRs, the first Haiku low-effort pass posted 210 comments, and the judges confirmed 14 distinct bugs. The first Luna low-effort pass posted 29 comments for 8 bugs. Haiku cost 2.3 times as much per confirmed bug (\$0.0106 vs.\ \$0.0046, 95\% CI for the ratio 1.06 to 3.74). This gap is larger than the 1.1 times estimate from the cost model in \cref{sec:5.2}.

On the 20 new OpenFeature PRs, 12 PRs got zero comments from all passes, and the judges confirmed zero bugs. With prompt caching, the Sonnet high-effort pass cost \$0.001 more than the low-effort pass (\$0.1494 vs.\ \$0.1485 in total for the 20 PRs). At uncached list rates, it cost \$0.039 more (\$0.1684 vs.\ \$0.1298 in total for the 20 PRs). Thus, prompt caching hid most of the extra cost of high effort (\cref{note:T8}).

\begin{figure}[!htb]
\centering
\includegraphics[width=\linewidth]{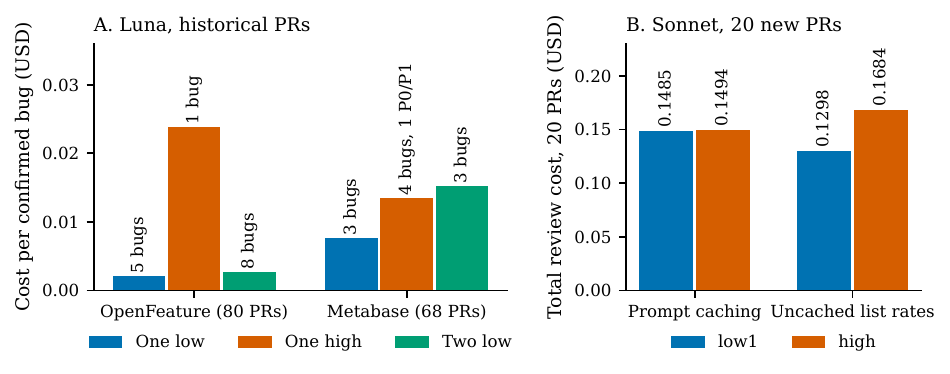}
\caption[Cost per confirmed bug on the historical PRs, and the effect of prompt caching on the Sonnet cost]{Cost per confirmed bug on the historical PRs, and the effect of prompt caching on the Sonnet cost.\newline
Panel A: Luna cost per confirmed bug on 80 OpenFeature PRs and 68 Metabase PRs ($K = 2$) (\cref{note:T8,note:T9}).\newline
Panel B: Sonnet review cost in total for the 20 new OpenFeature PRs, with prompt caching and at uncached list rates. The judges confirmed zero bugs on these PRs (\cref{note:T8}).}\label{fig:live}
\end{figure}

Silent reviews can miss bugs. Two AI auditors (GPT-6.3 Astra and Claude Opus 5.5) reviewed all 56 silent user-opened PRs without a comment cap. These PRs are 36 Metabase PRs, 17 historical OpenFeature PRs, and 3 new OpenFeature PRs. We excluded bot PRs. The two auditors agreed on 19 bugs (16 P2 and 3 P3) in 12 of the 56 PRs (21.4\%, 95\% CI 12.7\% to 33.8\%) (\cref{note:T12}). The auditors rated no bug as P0/P1 (0 of 56, 95\% upper bound 6.4\%). The author did not see the model labels and rated 11 of the 16 P2 bugs as P1. These bugs are in 7 of the 56 PRs (12.5\%, 95\% CI 6.2\% to 23.6\%) (\cref{note:T14}). The author is the only human rater.

\section{Output limits, added context, and filtering}\label{sec:7}

This section reports four small uncapped tests. Each test checks a risk or an option that the main benchmark does not cover (\cref{note:T2,note:T3,note:T4,note:T6,note:T14}).

At high effort, Sonnet and Sol wrote more comments on PRs with no known bugs. Sonnet added 0.77 to 1.19 comments per PR, and Sol added 0.65 to 1.02. All 95\% CIs are above zero (\cref{note:T3}). The author audited 24 sampled comments, half from each effort level. The author rated 20 as valid defects, 4 as nitpicks, and 0 as false positives (\cref{note:T14}). This audit checks clean-PR comments in general, not only the extra high-effort comments.

At medium effort, DeepSeek sometimes used all 32,768 output tokens on reasoning and returned no answer. This occurred in 8 of 40 buggy reviews and 23 of 96 clean reviews. With a limit of 65,536 tokens, all eight buggy reviews returned an answer. These failures do not explain the lower recall of DeepSeek. On PRs where both settings returned an answer, medium effort still had 12.6 to 13.4~pp lower recall than the \texttt{none} setting (\cref{note:T2}).

\begin{figure}[!htb]
\centering
\includegraphics[width=\linewidth]{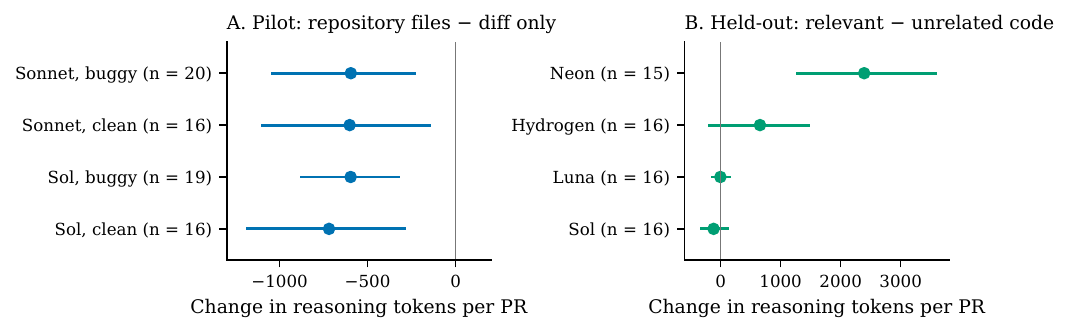}
\caption[Paired change in high-effort reasoning tokens per PR when the code context changes]{Paired change in high-effort reasoning tokens per PR when the code context changes.\newline
Panel A: The 20-PR pilot, repository files minus the diff only. The error bars show 95\% PR-level bootstrap CIs.\newline
Panel B: The 16 held-out PRs, relevant code minus unrelated code ($n = 15$ for Neon). The error bars show 95\% repository-clustered bootstrap CIs.}\label{fig:tokens}
\end{figure}

Repository files reduced reasoning tokens, but relevant code changed them for only one model. In the 20-PR pilot, repository files cut high-effort reasoning by 595 to 719 tokens per PR for Sonnet and Sol (\cref{fig:tokens}, Panel~A). On the 16 held-out PRs, relevant code gave no clear change against unrelated code for Hydrogen, Sol, and Luna. Neon used 2,392 more reasoning tokens with relevant code (\cref{fig:tokens}, Panel~B, and \cref{note:T4}).

A second model that checks each comment removed clean-PR comments, but it also removed real bug matches. The test used 5 buggy PRs and 5 clean PRs (\cref{note:T6}). When DeepSeek filtered Sol, matches fell from 11 to 5, and clean-PR comments fell from 13 to 5. When Sol filtered Sonnet, matches fell from 13 to 8, and clean-PR comments fell from 12 to 8.

\section{Recommendations and limitations}\label{sec:8}

\subsection{Recommendations}

Set a comment cap before each review. Under a two-comment cap on the 75-PR benchmark, high effort increased the cost per matched bug for every model. Only Sol found a significantly larger share of known bugs at high effort (\cref{sec:4.1}).

Compare models at low effort before you increase the effort. At low effort, Haiku matched 68 bugs and Sonnet matched 73, but Sonnet cost about 12 times as much per match (\cref{sec:5.1}). On the historical PRs, one low-effort pass also had the lowest cost per confirmed bug for Luna and Haiku (\cref{sec:6}).

Measure the cost per human-confirmed serious bug across all incoming PRs. Include silent reviews, bot PRs, failed calls, and cache charges (\cref{sec:6,sec:7}). Report both the billed cost with prompt caching and the cost at uncached list rates, because caching can make the cost gap between policies smaller (\cref{sec:6}). Ask maintainers to rate severity and false alarms on a sample of findings, mainly where the AI judges disagree (\cref{sec:5.2,sec:6}). We did not measure this cost across all PRs. Our cost figures count bugs that matched the benchmark or that two AI judges confirmed. The author audit checks only samples of these bugs (\cref{note:T14}).

\subsection{Limitations}
\begin{itemize}
  \item One person, the author, rated all 138 items in the human audit (\cref{note:T14}). The items are:
  \begin{itemize}
    \item 30 matches under the two-comment cap.
    \item 24 uncapped clean-PR comments.
    \item 36 benchmark severity items.
    \item 16 bugs that other models found in silent open-source PRs.
    \item 32 clean-PR comments under the two-comment cap.
  \end{itemize}
  The author did not see the model, the effort level, or the model audit labels. The author is not a maintainer of these repositories. The author rated unfamiliar code from PR diffs and excerpts in 10 programming languages. Of the 138 items, 11 are in C, C\#, Clojure, or Rust, which are not among the author's six qualified languages. The author possibly rated more findings as valid defects than maintainers would. We plan to add an independent second rater in a future revision.
  \item On the 75-PR benchmark, we tested only the two-comment cap. The five-comment cap ran only on the earlier 23-PR set (\cref{note:T9}). Thus, we do not know if high effort pays off on the 75 PRs when five comments are allowed.
  \item The historical replays tested only Luna and Haiku. Sonnet ran only on the 20 new OpenFeature PRs, where the judges confirmed no bugs. For the other models, we estimate the cost on these projects from the benchmark and the clean PRs, but we did not measure it on the projects (\cref{note:T8,note:T9}).
  \item The confirmed-bug counts on the two projects are small, at most 10 per policy on each project. No human checked the bugs that the judges confirmed in the Haiku replay. Sonnet, one of the two judges, comes from the same vendor as Haiku (\cref{note:T15}).
  \item Study B on 98 PRs ran later than the first runs. Thus, it cannot separate random variation between runs from possible changes in the model or the judge. Also, 11 low-effort retries have no usage logs for the first attempt, so the recorded spend is incomplete (\cref{note:T11}).
  \item The silent-PR audit excluded bot PRs (\cref{note:T12}).
  \item The early 20-PR pilot has two smaller gaps:
  \begin{itemize}
    \item The pilot precision checks used only three ratings per setting, all by one rater (\cref{note:T2}).
    \item Four single-run DeepSeek clean records differ from an earlier snapshot. The three-run clean split that \cref{sec:7} uses reproduces exactly (\cref{note:T7}).
  \end{itemize}
  \item All benchmark and open-source PRs come from public GitHub repositories. Thus, the models possibly saw them in pretraining data.
\end{itemize}

\appendix
\crefalias{section}{appendix}

\section{Protocol and transports}\label{note:T1}
All runs turned off repository browsing and tool use. Each model used one transport:
\begin{itemize}
  \item DeepSeek used an HTTP API gateway (OpenCode Zen), at the \texttt{none} and \texttt{medium} settings.
  \item Sol and Luna used the signed-in Responses client, at low and high effort.
  \item Sonnet used the isolated Claude CLI, at low and high effort.
  \item Neon and Hydrogen used the headless CLI. The runner kept only single-turn reviews with zero tool calls.
\end{itemize}
The early pilot used 20 buggy PRs (241 known bugs) and 16 signed-off clean PRs in five languages. The author used a code navigation tool to read each PR and made each verdict by hand. \Cref{tab:modelids} gives the API ID of each model.

\begin{table}[!htb]
\caption{Model API IDs. The runs took place from Nov 29 to Dec 15, 2026.}\label{tab:modelids}
\footnotesize
\centering
\begin{tabular}{@{}lll@{}}
\toprule
Role & Model & API ID \\
\midrule
Reviewer & GPT-6.2 Sol & \texttt{gpt-6.2-sol} \\
Reviewer & Claude Sonnet 5.5 & \texttt{claude-sonnet-5-5} \\
Reviewer & GPT-6 Luna & \texttt{gpt-6-luna} \\
Reviewer & Claude Haiku 5.5 & \texttt{claude-haiku-5-5} \\
Reviewer & Gemini 4 Hydrogen & \texttt{gemini-4-hydrogen} \\
Reviewer & Gemini 4 Neon & \texttt{gemini-4-neon} \\
Reviewer & DeepSeek V4.1 Flash & \texttt{deepseek-v4.1-flash} \\
Judge & GLM-5.3 & \texttt{glm-5.3} \\
Auditor & GPT-6.2 Astra & \texttt{gpt-6.2-astra} \\
Auditor & GPT-6.3 Astra & \texttt{gpt-6.3-astra} \\
Auditor & Claude Opus 5.5 & \texttt{claude-opus-5-5} \\
\bottomrule
\end{tabular}
\end{table}

\section{20-PR buggy pilot and output limit}\label{note:T2}
For each review, two judges from other model families scored the matches. Of the 240 reviews, 226 returned an answer. The CIs use 10,000 PR-level percentile bootstrap draws on paired PRs. High-minus-low pooled recall was $+2.5$~pp for Sonnet (diff and repository context) and $+2.1$ to $+2.7$~pp for Sol. All 95\% CIs include zero. On paired PRs where both settings returned an answer, DeepSeek had 12.6 to 13.4~pp lower pooled recall at medium effort than at the \texttt{none} setting. Separately, 8 of 40 buggy runs at medium effort hit the 32,768-token output limit. With a limit of 65,536 tokens, all 8 runs returned an answer. The pilot precision check used 3 ratings per setting (36 items), all by the author.

\section{16-PR clean split, uncapped}\label{note:T3}
Three uncapped repeats on 16 clean PRs gave 576 planned reviews. The usable reviews were:
\begin{itemize}
  \item Sol: 191 of 192.
  \item Sonnet: 133 of 192, because of 59 provider errors. Every PR still has Sonnet reviews.
  \item DeepSeek: 93 of 96 at the \texttt{none} setting, and 63 of 96 at \texttt{medium}. At \texttt{medium}, 23 reviews hit the output limit.
\end{itemize}
The CIs use 5,000 paired PR-level bootstrap draws. High effort added 0.77 to 1.19 comments per PR for Sonnet and 0.65 to 1.02 for Sol. All four 95\% CIs are above zero.

\section{Held-out 16-PR volume control and reasoning tokens}\label{note:T4}
A single Sonnet judge at low effort scored 759 of 768 uncapped reviews in three context settings on 16 PRs from 15 new repositories. All four length-matched recall 95\% CIs include zero. Under the random-choice rule in \cref{sec:3}, the expected changes are $-1.06$~pp (Neon), $-1.14$~pp (Hydrogen), $-0.44$~pp (Sol), and $-0.93$~pp (Luna).

In the 20-PR pilot, repository files reduced high-effort reasoning tokens for Sonnet ($-595$ on buggy PRs, $-602$ on clean PRs) and Sol ($-596$ and $-719$). All four 95\% CIs are below zero.

On the 16 held-out PRs, relevant code minus unrelated code gave a clear change only for Neon: $+2{,}392$ tokens per PR (95\% CI $+1{,}280$ to $+3{,}586$, $n = 15$). Against the diff only, Neon used 1,219 fewer tokens with unrelated code (95\% CI $-2{,}260$ to $-287$, $n = 15$). With relevant code, Neon used 1,137 more tokens than with the diff only (95\% CI $-383$ to $+2{,}562$, $n = 16$).

\section{Earlier 23-PR \texorpdfstring{$K = 2$}{K = 2} benchmark}\label{note:T5}
GLM-5.3 scored 197 of 207 reviews on 23 PRs from 16 repositories (217 known bugs). Of the other 10 reviews, 6 returned no answer, and 4 Sonnet grades stayed unresolved. The analysis weights each PR equally and uses repository-clustered 95\% bootstrap CIs. The complete low-and-high pairs are 23 PRs for Luna, 21 for Sol, and 21 for Sonnet. All three models have complete pairs on 19 PRs from 12 repositories.

\section{Second-pass filtering pilot}\label{note:T6}
\Cref{sec:7} gives the results. The 5 buggy PRs have 53 known bugs. A Claude quota block stopped the Sonnet judge. Thus, DeepSeek alone judged the Sol matches, and DeepSeek and Sol both had to confirm the Sonnet matches. The test judged only the comments that passed the filter. Thus, \cref{sec:7} reports only the high-effort pairs.

\section{Clean-lock check}\label{note:T7}
An older one-repeat snapshot of the DeepSeek clean results differs from the current records in 4 of 12 settings. \texttt{clean\_scorer.py} reproduces the three-repeat clean results in \cref{sec:7} exactly.

\section{OpenFeature PR stream}\label{note:T8}
The PRs come from five OpenFeature SDKs: Go, Python, Java, JavaScript, and .NET. A bug counted only when two blind judges confirmed a distinct failure. The Sonnet costs in \cref{sec:6} are totals for the 20 new PRs.

\section{Clean \texorpdfstring{$K = 2$}{K = 2} split, \texorpdfstring{$K = 5$}{K = 5} cap test, and Metabase replay}\label{note:T9}
\begin{itemize}
  \item Clean $K = 2$: 94 of 96 calls returned a valid answer. Two calls have no usage record: one Luna low call and one Sol low call.
  \item $K = 5$ cap: the change from $K = 2$ to $K = 5$ changed high-minus-low recall by the amounts below. Each change uses the PRs with valid grades in all four cells: 23 for Hydrogen, 22 for Luna, and 21 for Sol.
  \begin{itemize}
    \item $+5.43$~pp for Hydrogen (95\% CI $+1.94$ to $+9.59$).
    \item $-5.54$~pp for Luna ($-14.10$ to $+1.37$).
    \item $+1.25$~pp for Sol ($-3.69$ to $+7.26$).
  \end{itemize}
  \item Metabase: users opened 75 of the 80 PRs, and bots opened 5. Of the 80 PRs, 68 are complete, and 12 are unresolved.
\end{itemize}

\section{Pre-specified 75-PR benchmark: Luna and Haiku}\label{note:T10}
We froze the plan on Dec 11, 2026, and made zero deviations. The plan was not externally registered. Each repository gave at most 4 PRs. Haiku cost \$0.10 per million input tokens and \$0.50 per million output tokens at uncached list rates. Above 100,000 input tokens, the rates are five times higher. Luna returned 217 of 225 usable reviews. The 8 reviews with broken JSON scored 0 at full cost. GLM-5.3 left 4 Haiku grades unresolved. Without them, the Haiku gain was $+2.69$~pp ($p = 0.212$). GPT-6.2 Astra agreed with GLM-5.3 on 50 of 60 sampled reviews. Repository-level sign-flip tests (10,000 draws) with Holm correction gave $p = 0.276$ for Luna and $p = 0.174$ for Haiku. The Luna-minus-Haiku difference had $p = 0.763$, without correction.

\section{Study B: Luna repeatability across 98 PRs}\label{note:T11}
Study B ran 392 new Luna reviews on the same packets for all 98 PRs from 43 repositories. Each PR got two low-effort and two high-effort reviews. Five malformed low-effort replies scored 0, and no grades were unresolved. Astra agreed with GLM-5.3 on 54 of 60 sampled reviews. Eleven low-effort retries have no usage record for the first attempt.

\section{Pre-specified extension: Hydrogen, severity ratings, and silent audit}\label{note:T12}
We logged two changes before scoring. The quota check now reads only the error output and the metadata, not the model reply. The remaining Opus severity calls moved to the isolated Claude CLI, with the same inputs. Hydrogen returned 224 of 225 usable reviews, with 1 unresolved grade. Astra agreed with GLM-5.3 on 13 of 15 sampled reviews. Each Hydrogen call includes a fixed preamble of 11,006 input tokens. Astra and Opus agreed on 96.8\% of the serious and non-serious labels ($\kappa = 0.583$). The silent-PR audit excluded bot PRs.

\section{Higher-cost 75-PR runs and clean-PR checks}\label{note:T13}
Sol and Sonnet used the same packets and prompt as \cref{note:T10}, at uncached list rates of \$2 and \$10 per million input and output tokens. All 450 reviews returned valid JSON with usage records (\cref{tab:frontierruns}). Repository-level sign-flip tests (10,000 draws) with Holm correction gave $p = 0.007$ for Sol and $p = 0.718$ for Sonnet.

\begin{table}[!htb]
\caption{Freeze dates and grade checks for the Sol and Sonnet runs on the 75 PRs.}\label{tab:frontierruns}
\footnotesize
\centering
\begin{tabular}{@{}llll@{}}
\toprule
Run & Frozen & Unresolved grades & Astra agreement \\
\midrule
\texttt{low1} & Dec 12 & 8 (2 Sol, 6 Sonnet) & 24 of 30 \\
\texttt{high} & Dec 14 & 1 (Sonnet) & 24 of 30 \\
\texttt{low2} & Dec 15 & 3 (1 Sol, 2 Sonnet) & 27 of 30 \\
\bottomrule
\end{tabular}
\end{table}

Haiku returned 32 of 32 valid calls on the 16 clean PRs. On the 91 low-effort clean-PR comments, Astra and Opus gave the same four-class label to 50 comments ($\kappa = 0.39$).

\section{Blinded author audits}\label{note:T14}
The author rated all 138 items alone, blind to the model, the effort level, and the model labels. The author is not a maintainer of the audited repositories (\cref{tab:audits}).

\begin{table}[!htb]
\caption{The five packets of the author audit.}\label{tab:audits}
\footnotesize
\begin{tabularx}{\linewidth}{@{}l>{\raggedright\arraybackslash}p{1.9in}X@{}}
\toprule
Packet & Items & Details not given in the body \\
\midrule
1 & 30 $K = 2$ matches from the 23-PR set & None. \Cref{sec:4} gives the results. \\
2 & 24 uncapped clean-PR comments (12 low, 12 high) & Of the 20 valid defects, 17 are P1 and 3 are P2. The 95\% Wilson CI for 20 of 24 is 64\% to 93\%. \\
5A & 36 benchmark bugs & $\kappa = 0.25$ between the author and the dual-model serious label. \\
5B & 16 model-confirmed P2 bugs on silent PRs & None. \Cref{sec:6} gives the results. \\
6 & 32 $K = 2$ clean-PR comments (8 for each model) & Of the 25 valid defects, 2 are P0, 21 are P1, and 2 are P2. The four-class $\kappa$ is 0.34 against Astra and 0.11 against Opus. \\
\bottomrule
\end{tabularx}
\end{table}

\section{Haiku replay of the 160 historical PRs}\label{note:T15}
We fixed the plan, code, prompts, and cohort by hash on Dec 15, 2026, before the first Haiku review. The plan was not externally registered. Haiku reviewed the same packets as Luna, with two low passes and one high pass for each PR, in counterbalanced order. Of the 480 reviews, 477 were valid. The three invalid reviews were low-effort reviews, and they scored 0 at full cost.

GLM-5.3 and Sonnet graded the pooled Haiku and Luna comments for each PR, blind to model and effort. A bug counted only when both judges supported it and quoted matching code from the diff. Comments that either judge grouped together counted as one bug. One Metabase PR had no usable GLM-5.3 grade, so we excluded it. Costs use uncached list rates of \$0.10 and \$0.50 per million input and output tokens for both models. When each judge graded alone, one low pass still cost less per bug than one high pass. The strict grouping rule left 36 of 160 PRs unresolved.
\end{document}